\documentclass[twocolumn]{aastex631}

\usepackage{graphicx}
\usepackage{amsmath}
\usepackage{amssymb}
\usepackage{hyperref}
\usepackage{xfrac}
\usepackage{soul}
\usepackage{mathtools}
\usepackage{natbib}
\usepackage{xfrac}
\usepackage{verbatim}
\usepackage{empheq}

\definecolor{purple}{RGB}{160,32,240}

\newcommand{\Mstar}{M_{\star}}

\newcommand{\Mj}{M_{\rm J}}

\newcommand{\Rj}{R_{\rm J}}

\newcommand{\vk}{v_{\rm K}}
\newcommand{\Mp}{M_{\rm p}}
\newcommand{\Rp}{R_{\rm p}}
\newcommand{\Np}{N_{\rm p}}

\newcommand{\uperp}{u_{\perp}}
\newcommand{\bperp}{b_{\perp}}
\newcommand{\bperptwod}{b_{\perp,\rm 2D}}
\newcommand{\bperpthreed}{b_{\perp,\rm 3D}}
\newcommand{\Rh}{R_{\rm H}}
\newcommand{\vh}{v_{\rm H}}
\newcommand{\eeq}{\langle e  \rangle}
\newcommand{\ieq}{\langle i \rangle}
\shorttitle{Ejection-dominated dynamics}
\shortauthors{Choksi and Murray-Clay}

\begin{document}

\title{The scattering dynamics of distant giant planets and brown dwarfs}

\author[0000-0003-0690-1056]{Nick Choksi}
\affiliation{Division of Geological and Planetary Sciences, California Institute of Technology, Pasadena, CA 91125, USA}
\author[0000-0003-0690-1056]{Ruth Murray-Clay}
\affiliation{Department of Astronomy \& Astrophysics, University of California, Santa Cruz, CA 95064, USA}

\email{nchoksi@caltech.edu}


\begin{abstract}
We study how planet-planet scattering unfolds far from the star, where physical collisions are rare and ejections are common (Safronov numbers $\gg 1$). As long as systems start sufficiently crowded, the final eccentricity distribution is independent of input parameters. This equilibrium distribution is sub-thermal and peaks at $\langle e \rangle \sim 0.5$. Inclinations are harder to excite than eccentricities, so scattered systems do not always exhibit equipartition. The final number of bound companions is usually one or two. We show that in this ejection-dominated regime, the outcomes of scattering can be reproduced statistically using analytic models built on viscous stirring theory and phase-space arguments. Our predicted $\langle e \rangle$ matches that of brown dwarf companions detected by direct imaging and \textit{Gaia} astrometry, suggesting that their excited orbits were established in an epoch of dynamical violence -- and not necessarily by formation physics, as commonly assumed. The initial multiplicity needed to trigger instability is $\gtrsim$3 for systems of $\sim$30$M_{\rm J}$ companions, but rises to $\gtrsim$5 for systems of Jupiter-mass companions. Thus the observed decline in eccentricity below $\sim 10\,M_{\rm J}$ may reflect how lighter companions are progressively more difficult to destabilize.
\end{abstract}

\keywords{planets and satellites: dynamical evolution and stability --- planets and satellites: formation}


\section{Introduction}
\label{sec:Intro}
Observations are beginning to characterize the outer parts of planetary systems at orbital distances $\sim$1-100 au. The dominant demographics observed at these separations are giant planets and brown dwarfs weighing $\sim$1-100 $M_{\rm J}$. They are detected from $\sim$1-10 au by radial velocity and astrometric monitoring of the host star \citep[e.g.][]{rosenthal_etal_2021, gaia_exoplanet_catalog}, and at $\gtrsim$10 au by high-contrast imaging \citep[e.g.][]{nielsen_etal_2019}.

The orbits of these companions provide clues to their formation and/or evolutionary histories. But because of the $\sim$1-1000 yr orbital periods involved, measuring the orbits of distant companions requires patience. 
Having accumulated long enough baselines, surveys are now delivering population-level constraints on orbital semimajor axes, eccentricities, and inclinations beyond 1 au \citep{bowler_etal_2020, rosenthal_etal_2021, nagpal_etal_2023, doo_etal_2023, gilbert_etal_2026, roberts_etal_2026, bowler_etal_2026, blunt_etal_2026}.

The emerging consensus from such studies is that more massive companions are dynamically hotter. Among the directly imaged population at tens of au, objects weighing $\lesssim 10 \Mj$ have a typical $e \sim 0.15$, compared to $e \sim$ 0.5 at higher masses \citep{bowler_etal_2020, roberts_etal_2026}. Closer in, radial velocity and
astrometric surveys resolve a smooth trend in mass, with eccentricities steadily climbing
to $e\sim$ 0.5 as mass increases to
$\sim$10 $\Mj$ (\citealt{gilbert_etal_2026}; \citealt{bowler_etal_2026}; see also \citealt{ribas_miralda-escude_2007} for an early recognition of this trend). Understanding this behavior and the characteristic eccentricity $e \sim 0.5$ is a goal of this study.

\begin{table*}
    \centering
    \begin{tabular}{lcc}
        \hline
        \hline
        Parameter & Description & Values tested  \\
        \hline
        $N_{\rm init}$ & Initial number of objects & 2-10 \\ 
        $m$ & Companion masses & 1-30 $M_{\rm J}$ \\ 
        $\mathrm{max}\,e_{\rm init}$ & Initial eccentricity drawn uniformly between 0-$\mathrm{max}\,e_{\rm init}$  & 0.01-0.6 \\ 
        $\mathrm{max}\,i_{\rm init}$ & Initial inclination drawn uniformly between 0-$\mathrm{max}\,i_{\rm init}$  & 0.01-0.6 rad\\ 
        $(a_{\rm min}, a_{\rm max})$ & Semimajor axis range  & (10 au, 100 au) \\ 
        \hline
        \hline
    \end{tabular}
    \caption{Summary of parameters for $N$-body scattering simulations. Each run is initialized with $N_{\rm init}$ substellar companions of mass $m$. The semimajor axes of the companions are drawn randomly in logspace between $a_{\rm min}$ and $a_{\rm max}$, and their initial eccentricities and inclinations are each drawn uniformly between zero and $\mathrm{max}\,e_{\rm init}$ or $\mathrm{max}\,i_{\rm init}$. We show that in the limit of large Safronov numbers, none of these parameter choices matter much because systems tend towards a scattering equilibrium.
    }
    \label{tab:models}
\end{table*}

In this paper we consider the evolution of giant planets and brown dwarfs born in a circumstellar disk. We are agnostic as to whether such objects formed by core accretion or Toomre-like gravitational instability. In either case, we expect them to emerge from the disk on dynamically cold orbits.\footnote{Toomre-like fragmentation out of a self-gravitating disk might seed some small primordial eccentricity. But this should not exceed the disk aspect ratio $h/a \sim 0.1$ given that disk gravito-turbulence is at most transonic \citep{shi_chiang_2014}. Turbulence in molecular clouds is thought to be supersonic and may be responsible for the large eccentricities of the most massive brown dwarf companions and stellar multiples \citep{xu_etal_2023}.} We consider how these orbits excite after the disk has cleared.

One way to excite eccentricities and inclinations is via gravitational scattering,
in which companions undergo a chaotic series of close encounters. Many groups have used $N$-body simulations to study this process, with a focus on planets at $\lesssim$1 au \citep[e.g.][]{juric_tremaine_2008, chatterjee_etal_2008, ford_rasio_2008, frelikh_etal_2019}. 
But the results of past studies do not port over to the outer parts of planetary systems. That is because far out, the gravity of the star is weak. We can quantify this behavior using the Safronov number
\begin{align}
\Theta &\equiv \left(\frac{v_{\rm esc}}{\vk}\right)^2 \nonumber \\
&\sim 1\left(\frac{m}{\Mj}\right)\left(\frac{r}{R_{\rm J}}\right)^{-1}\left(\frac{a}{1\,\rm au}\right),
\label{eqn:safronov}
\end{align}
where $\vk$ is the Keplerian orbital speed at orbital distance $a$ and $v_{\rm esc} = \sqrt{Gm/r}$ is the escape speed from the surface of an object of mass $m$ and radius $r$ \citep[e.g.][]{rice_etal_2026}. The outcome of close encounters  depends on $\Theta$. When $\Theta < 1$, bodies excite each other's eccentricities until they undergo a physical collision. When $\Theta > 1$, the stellar gravity is weak enough that bodies can kick each other onto unbound orbits before they collide. 

The distant and massive companions probed by recent observations have $\Theta \gg 1$. That motivates us to study how scattering unfolds in this regime. Our goal is to understand the evolution and end state of scattering populations. Although scattering is chaotic, we will show that outcomes converge in a statistical sense. Furthermore, we show how in this limit of large Safronov numbers, we can build intuition and predict statistical outcomes using analytic arguments, rather than relying solely on $N$-body simulations.

This paper is organized as follows. Section \ref{sec:nbody} describes our $N$-body simulations. Section \ref{sec:analytic} interprets these results analytically. Section \ref{sec:summary} summarizes our findings and discusses how they fit in with current observations.

\begin{figure*}
\centering
\includegraphics[width=\textwidth]{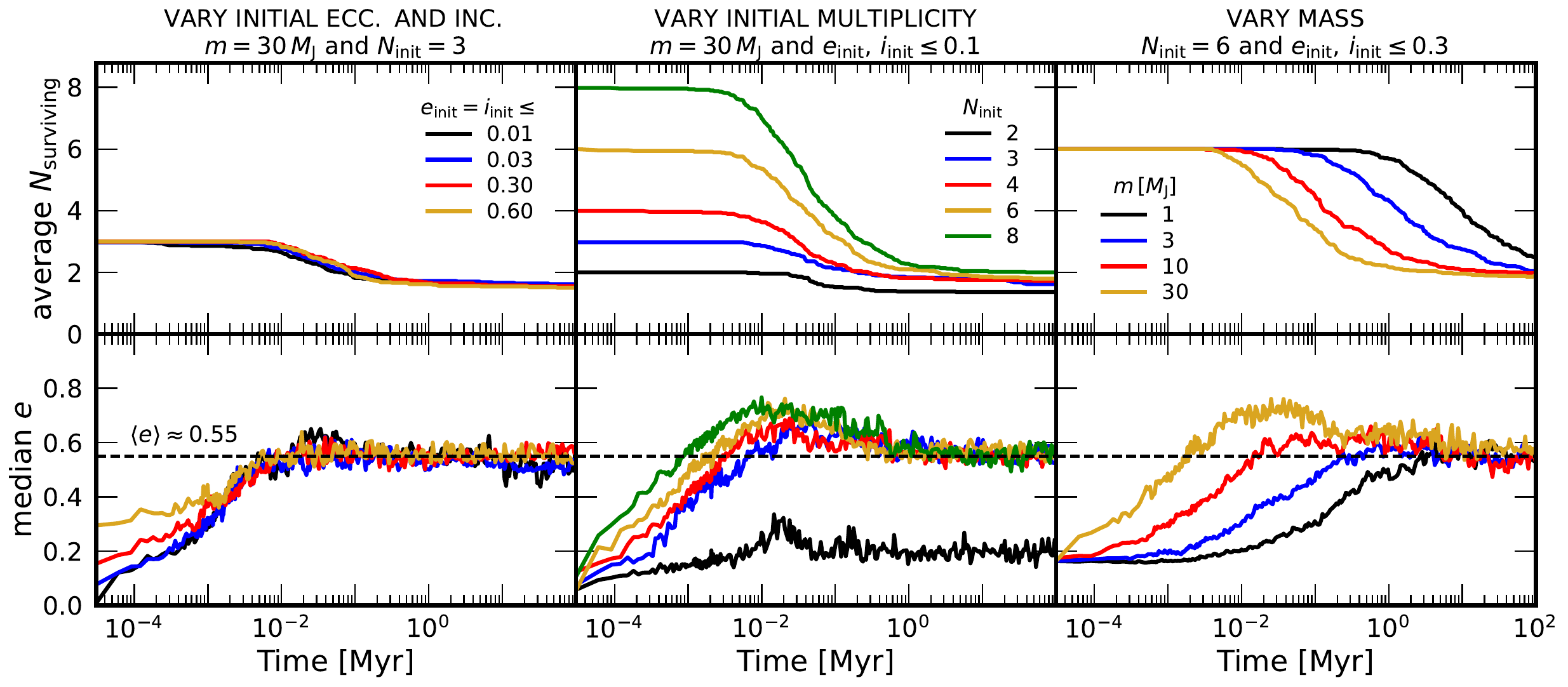}
\caption{Summary of evolutions in our $N$-body scattering simulations. The top row plots average multiplicity and the bottom row plots the median eccentricity of bound companions. Each column varies one parameter at a time while holding others fixed as labeled. Eccentricities start at a median $\mathrm{max}\,e_{\rm init}/2$ and gradually excite due to scattering. As long as systems start sufficiently packed, scattering results in a characteristic eccentricity of $\langle e \rangle \sim$ 0.5, independent of input parameters (see Fig.~\ref{fig:ehist} for associated eccentricity distributions). The average number of bound objects also converges to $N_{\rm surviving} \approx$ 2. We emphasize that $\eeq$ is independent of inputs only for systems that are packed enough to trigger dynamical instability. The black curve in the middle panel shows a case with $N_{\rm init} = 2$ that does not meet this requirement. Without close scattering encounters to exchange energy/angular momentum, this ensemble of systems does not reach statistical equilibrium. Figure~\ref{fig:en_cdf} explores how the threshold for instability depends on mass. }

\label{fig:ne_evolution}
\end{figure*}
\begin{figure}
\centering
\includegraphics[width=\columnwidth]{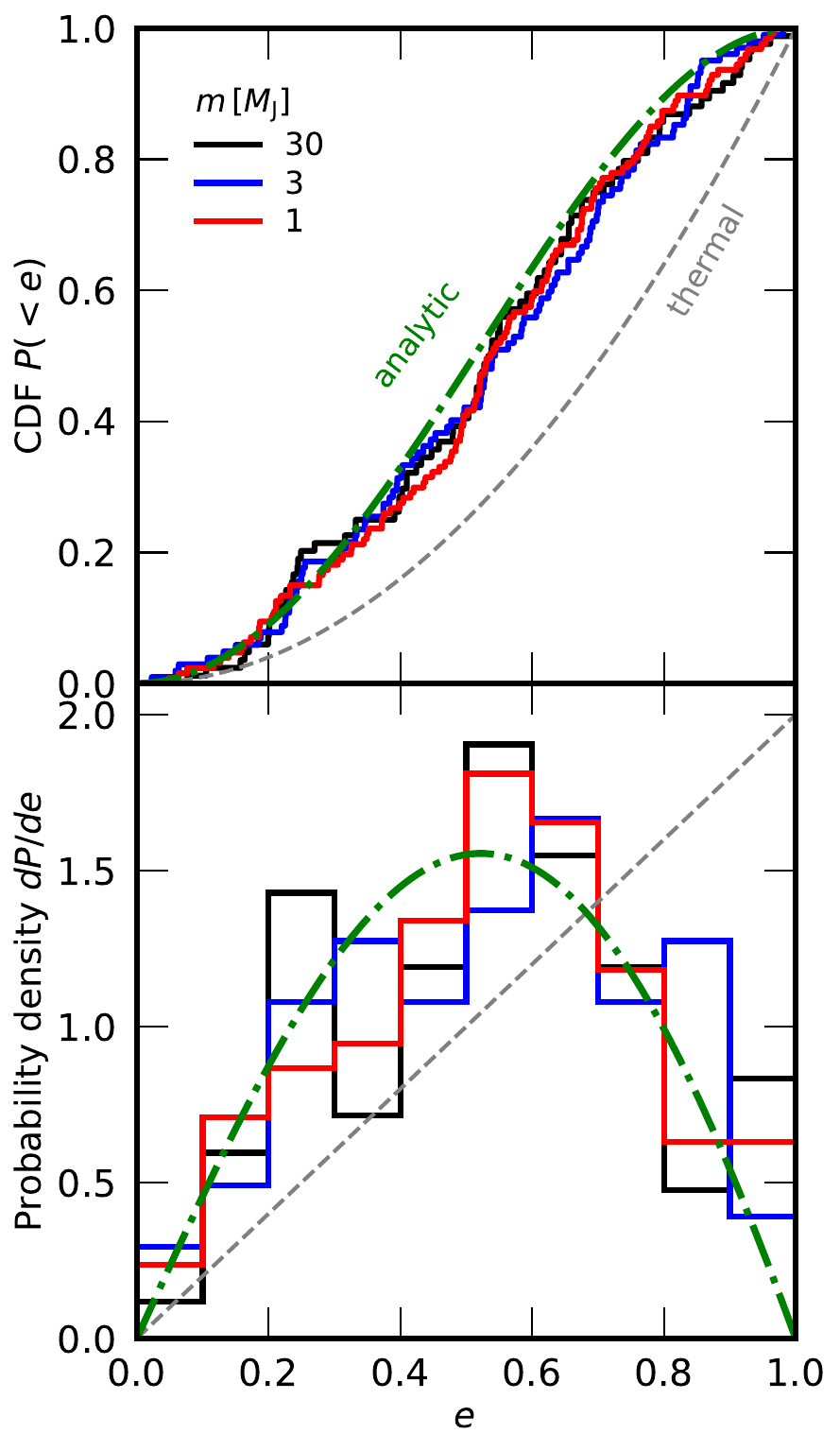}
\caption{Final eccentricity distributions obtained from our scattering simulations. The top panel plots the cumulative probability distribution and the bottom panel plots histograms. Solid curves plot simulation results for three different planet masses, with $\mathrm{max}\,e_{\rm init} = \mathrm{max}\,i_{\rm init} = 0.1$ and $N_{\rm init} = 6$. Different initial conditions result in indistinguishable eccentricity distributions, consistent with the converged median eccentricities plotted in Fig.~\ref{fig:ne_evolution}.  The dash-dot green curve plots a prediction from our analytic model, in which eccentricity evolution is modeled as a random walk with an absorbing boundary (section \ref{sec:analytic}). The gray dashed curve in either panel plots a thermal eccentricity distribution $dP/de = 2e$.
}
\label{fig:ehist}
\end{figure}

\begin{figure}
\centering
\includegraphics[width=\columnwidth]{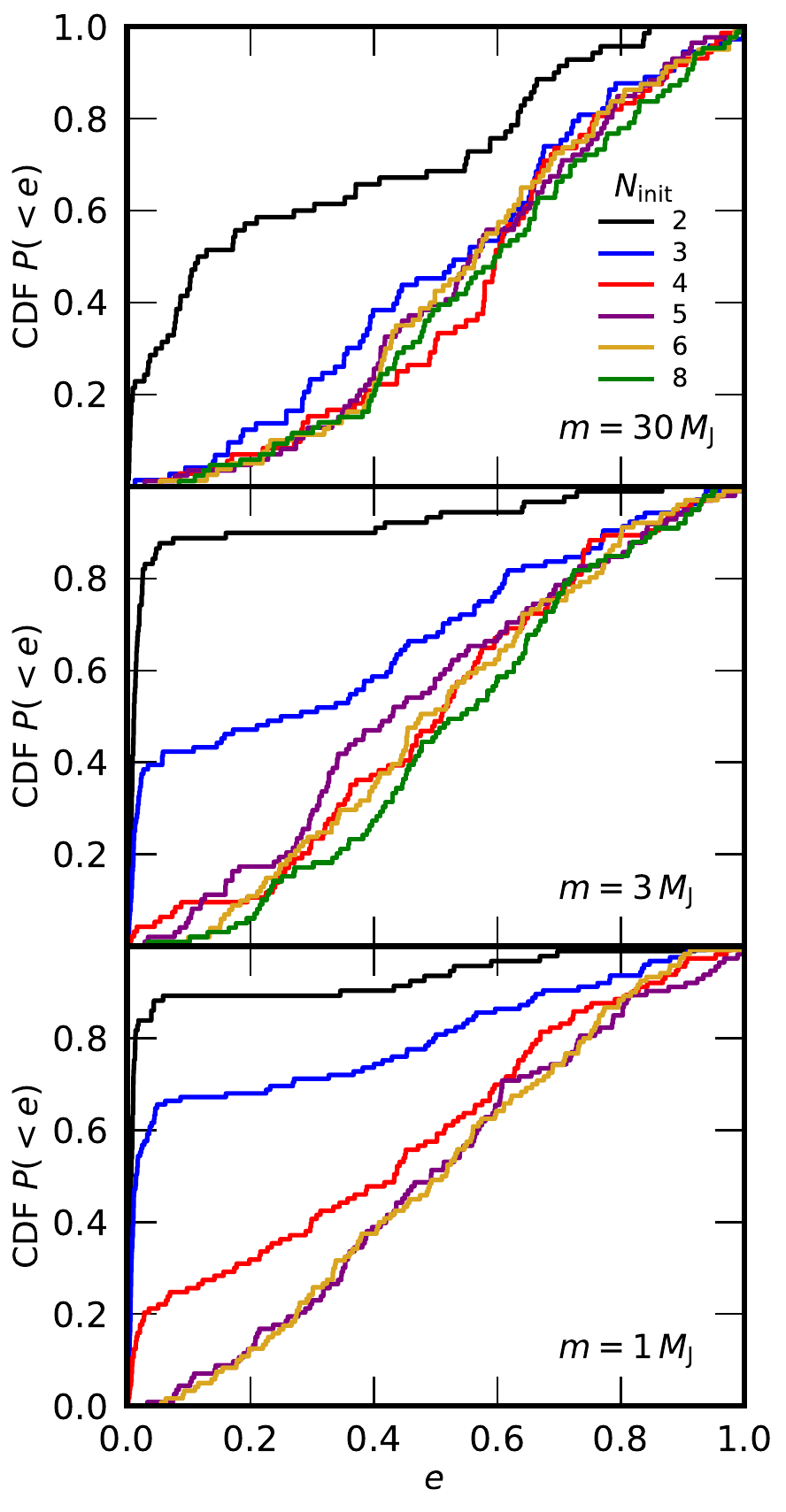}
\caption{Survey of the initial multiplicity required to reach the statistical equilibrium. Curves show the cumulative probability distributions for eccentricity measured from simulations. Each panel tests a different planet mass $m$ while varying $N_{\rm init}$. In all these runs, initial eccentricities/inclinations are uniform between $0-0.01$. At brown dwarf-like masses of $30\,\Mj$, $N_{\rm init} \gtrsim 3$ suffices to converge to the equilibrium eccentricity distribution. But a system of Jupiter-mass companions needs $N_{\rm init} \gtrsim 5$ to destabilize and reach the scattering equilibrium. 
}
\label{fig:en_cdf}
\end{figure}

\begin{figure}
\centering
\includegraphics[width=\columnwidth]{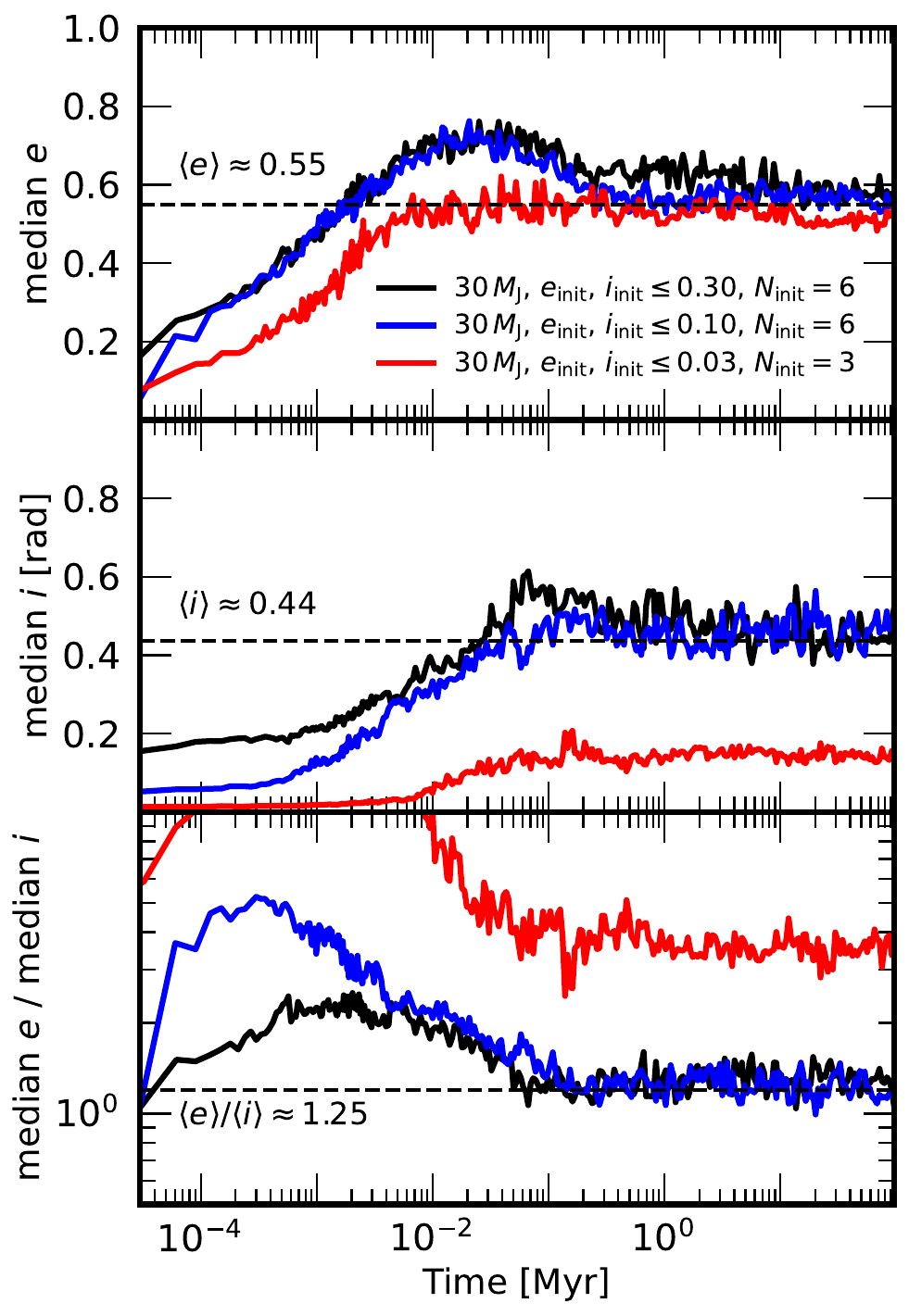}
\caption{Comparison of eccentricity and inclination growth over time. The top panel plots the evolution of median eccentricity. The middle panel plots median inclinations. These are measured with respect to the system's initial midplane and are thus equivalent to stellar obliquities assuming the parent disk is coplanar with the star's equator. The final panel plots the ratio of the median eccentricity to the median inclination. Inclination growth saturates at $\langle i \rangle \sim 0.5$ rad, such that $\langle e \rangle / \langle i \rangle \sim 1$. But we emphasize that it is harder for inclinations to equilibrate than it is for eccentricities. Comparing curves of the same color in the first two panels, we see that inclinations grow more slowly than eccentricity. Furthermore, more crowded initial conditions are required for inclinations to reach equilibrium. The red curve demonstrates this point by showing a case with an initial multiplicity $N_{\rm init} = 3$, in which eccentricities equilibrate but inclinations do not. Thus scattering may naturally produce $i < e$.
}
\label{fig:incev}
\end{figure}

\begin{figure}
\centering
\includegraphics[width=\columnwidth]{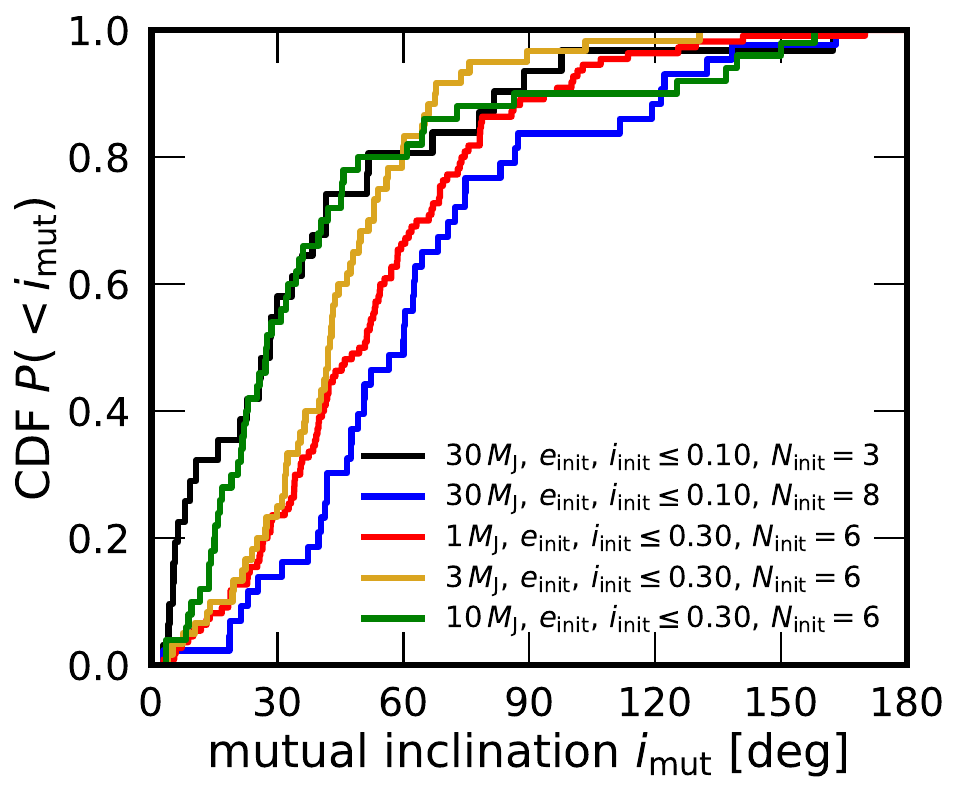}
\caption{Cumulative distributions of mutual inclinations measured at the end of our simulations. Each curve pools all pairs of bound companions from the
realizations of a given model that retain two or more bound companions. Scattering produces
large mutual inclinations, with medians of $\sim$30--60$^\circ$. Unlike the
eccentricity distributions (Fig.~\ref{fig:ehist}), the mutual inclination distributions
vary from model to model. We attribute this to inclinations equilibrating more slowly
than eccentricities (Fig.~\ref{fig:incev}).}
\label{fig:imut}
\end{figure}

\section{N-body integrations}
\label{sec:nbody}
We simulate planet-planet scattering far from the star.\footnote{For simplicity, in Sections 2 and 3 of this paper we use the term ``planet'' to refer to all substellar companions, regardless of whether their mass exceeds the deuterium burning limit. In Section 4 we address how our results bear on the observed differences in the eccentricities of more massive brown dwarfs and less massive giant planets.}   Our simulations start by laying down a number of planets, seeded with some initial eccentricity/inclination. Below we detail our fiducial setup and model variations. Throughout the rest of this paper, we will show that most of the choices made below do not affect end states because scattering systems tend toward a statistical equilibrium.

\subsection{Simulation setup}
Each simulation is initialized with $N_{\rm init} = 2-10$ planets of mass $m = \{1,\,3,\,30\} \Mj$ in orbit around a star of mass $\Mstar = 1\,M_{\odot}$. Across our parameter space, the total mass in the companions never exceeds $\sim$20\% of the primary mass, so that we can still largely think of the dynamics as that of a planetary system dominated by a central star. In the ejection-dominated limit $\Theta \gg 1$, planets never pass close enough to each other for their physical sizes to matter. For most of our runs, we fix planet sizes to $r = R_{\rm J}$. In the Appendix, we test $r = 3\, R_{\rm J}$ to show that results do not depend on physical size.

In most of our models, the planets' semimajor axes are drawn randomly in logspace between $a_{\rm min} = 10$ au and $a_{\rm max} = 100$ au. Our results should not be sensitive to these boundaries, so long as Safronov numbers are $\gtrsim 1$ (equation \ref{eqn:safronov}). For companions more massive than Jupiter, this condition holds down to semimajor axes $\sim$1 au. In the Appendix, we confirm numerically that changing the initial semimajor axes does not affect outcomes.

The initial eccentricities and inclinations are drawn randomly from a uniform distribution between zero and some value $\mathrm{max}\,e_{\rm init} = \mathrm{max}\,i_{\rm init}$. We test $\mathrm{max}\,e_{\rm init} = \mathrm{max}\,i_{\rm init} = \{0.01, 0.1,\,0.3,\,0.6 \}$. 

 We use the \texttt{ias15} integrator in the \texttt{rebound} $N$-body package to simulate systems described above. Integrations are performed in the center-of-mass frame. Every 30 years, we remove any planets whose heliocentric distance exceeds 3000 au and shift the coordinate system onto the new center-of-mass. Simulations are run for $t = 100$ Myr. We chose this runtime for two reasons. First, it matches the typical age of companions that are detected by direct imaging \citep[e.g.][]{bowler_etal_2020}. Second, at this point systems appear to have settled down and achieved a statistical equilibrium, without much change in the distribution of orbital eccentricities and inclinations. Because our setup is chaotic, for each set of parameters we run $N_{\rm sim} = 50$ realizations to understand outcomes on a statistical level.

Table \ref{tab:models} summarizes our input parameters.

\subsection{Simulation results}
Most of our simulations evolve in a similar fashion. The planets, on dynamically unstable orbits, scatter and excite each other's non-circular velocities. As the scattering proceeds, eccentricities pump until they saturate at a median value of $\langle e \rangle = 0.55$. Figure \ref{fig:ne_evolution} plots this evolution and shows that this final median eccentricity is robust to variations in the initial number of objects, their initial eccentricities/inclinations, and changing their mass from $\sim$1$M_{\rm J}$ giant planets to $\sim$30$\Mj$ brown dwarfs. The time it takes to reach this equilibrium depends on these various properties, but the final state does not. This eccentricity is larger than the typical $\eeq \sim 0.3$ often reported from planet-planet scattering simulations \citep{juric_tremaine_2008, ford_rasio_2008, frelikh_etal_2019} because past studies have focused on scattering close-in, where Safronov numbers are order-unity.

We expand on the characteristic eccentricity $\eeq$ by plotting in Figure \ref{fig:ehist} the full distribution of eccentricities. That figure shows that all the runs produce indistinguishable eccentricity distributions in addition to the universal $\eeq$ discussed above. A common benchmark is the ``thermal'' distribution $dP/de = 2e$, which obtains when objects distribute uniformly in phase space. Compared to this distribution (gray curve), we predict fewer high-eccentricity orbits. In section \ref{subsec:phase_space} we explain why ejection-dominated scattering produces this sub-thermal distribution.

Only one of our runs bucks these trends. That run has just $N_{\rm init}=2$ (black curve in Fig.~\ref{fig:ne_evolution}). The initial conditions of this model are apparently not sufficiently packed to trigger dynamical instability that erases initial conditions (see also \citealt{juric_tremaine_2008} who identify similar ``inactive'' simulations). Figure \ref{fig:en_cdf} explores the conditions required to settle into the equilibrium distribution. At brown dwarf-like masses of $30\,\Mj$, $N_{\rm init} \geq 3$ suffices to converge. But systems of Jupiter-mass companions need to be more packed, with $N_{\rm init} \gtrsim 5$. 

Figure \ref{fig:ne_evolution} shows that shortly after the typical eccentricity saturates, the number of objects in the system begins to decrease. Because the scattering is staged far from the star, nearly all of the decline is due to ejections and not physical collisions. The typical number of bound survivors is one or two, with an average of about 1.7 (see also \citealt{hadden_wu_2026} who report similar behavior in their simulations). Figure \ref{fig:ne_evolution} shows that this value is again independent of initial conditions.

Figure \ref{fig:incev} considers how inclinations grow as a result of scattering. These inclinations are measured relative to the initial system midplane. Assuming the natal disk's angular momentum is aligned with the stellar spin, these inclinations can be interpreted as stellar obliquities. The first thing to note is that, like the eccentricities, the inclinations also saturate to an equilibrium  $\ieq  \approx 0.44$ rad. Thus the equilibrium eccentricities and inclinations are in equipartition, with $\eeq/\ieq \sim 1$. Figure \ref{fig:incev} also  demonstrates that inclinations grow more slowly with time than the eccentricities, and require somewhat more packed initial conditions to achieve statistical equilibrium. Thus if systems are found with typical $i < e$ it should not necessarily be interpreted as inconsistent with a history of scattering. Figure \ref{fig:imut} plots distributions of mutual inclinations of surviving pairs (and not inclinations of individual objects with respect to the initial disk midplane as in Figure \ref{fig:incev}). Scattering can produce large mutual inclinations of order 30$^{\circ}-60^{\circ}$. But the distributions differ from model to model, unlike the
eccentricity distributions. This spread is consistent with
the idea that inclinations are slower to equilibrate than eccentricities, so that their
final values can retain a memory of the initial conditions.

In Appendix \ref{sec:appendix_params} we show that the scattering equilibrium largely does not depend on the semimajor axis boundaries of our simulated systems, the physical sizes of the planets, or the initial interplanetary spacings.

\section{Analytic models}
\label{sec:analytic}
In this section we develop analytic models to explain our simulation data. First, we study how the typical eccentricities and inclinations evolve due to scattering. Then, we derive a model for the equilibrium distributions (not just the typical value) uncovered in our simulations.

\subsection{Viscous stirring}
\label{subsec:viscous_stirring}
We consider a population of $\Np$ planets chaotically interacting with one another around a characteristic orbital radius $a$. We call the non-circular component of a planet's velocity $u$ and the vertical component of its velocity $\uperp$. The associated eccentricities and inclinations are $e \sim u/\vk$ and $i \sim \uperp/\vk$. We consider how $u$ and $\uperp$ evolve as a result of gravitational encounters in the sea of scattering bodies. Because we are interested in the ejection-dominated regime, we assume that $u$, $\uperp < v_{\rm esc}$, so that gravitational focusing is always important. Our approach draws on ideas from the theory of viscous stirring, pedagogically described by \cite{gls04}. They consider how a population of ``big'' bodies viscously stirs a population of ``small'' bodies (e.g.~planets stirring planetesimals). We adapt these ideas to consider how the big bodies stir each other. Some of the expressions below are taken from \cite{gls04}, while others extend their theory to new regimes not considered therein. To build intuition, we start by working to order of magnitude. Later, we calibrate order-unity coefficients against our simulations.  

\subsubsection{Shear-dominated regime}
Initially, eccentricities and inclinations are small. Thus when two bodies encounter each other, their relative velocity is set by Keplerian shear.
We are interested in the impact parameter $b$ within which two bodies of equal mass $m$ must pass to change each other's random velocities by an amount $\Delta u$ of order $u$. In the impulse approximation, that distance is defined by the condition
\begin{align}
\Delta u \sim \frac{Gm}{b^2} \times \frac{2b}{(3/2)\Omega b}  \sim u,
\label{eqn:deltau_shear}
\end{align}
where $(3/2)\Omega b$ is the shear velocity and $\Omega = \sqrt{G\Mstar/a^3}$ is the Keplerian orbital frequency at the characteristic semimajor axis. From this constraint, we identify
\begin{align}
b \sim \Rh\left(\frac{\vh}{u}\right)^{1/2}.
\label{eqn:bshear}
\end{align}
Here $\Rh \equiv (m/\Mstar)^{1/3}a$ is the Hill radius and
\begin{align}
\nonumber \\
v_{\rm H} \equiv \Omega \Rh
\end{align}
is the Hill velocity. This ``shear-dominated" regime is valid for $u < v_{\rm H}$, so that $b > R_{\rm H}$.

As the planets undergo a series of uncorrelated encounters, their random velocity vectors random walk so that $du^2/dt \sim \mathcal{R}\times (\Delta u)^2$ for encounter rate $\mathcal{R}$. Since $\Delta u \sim u$ for encounters around the critical impact parameter $b$, to order-of-magnitude a factor of $u$ cancels out from each side of this expression. Thus we obtain the evolution equation
\begin{align}
\frac{du}{dt} \sim \frac{\Np}{a^2 \uperp/\Omega} \times b\frac{\uperp}{\Omega} \times \frac{3}{2}\Omega b \times u.
\label{eqn:dudt_shear}
\end{align}
The first term above represents the volumetric number density of scatterers, the third term represents the Keplerian shear speed, and the final term is the velocity impulse imparted per encounter. The second term represents the geometric cross-section presented by the sea of scatterers. For this term, we have assumed a ``2D'' geometry where the particle disk height
\begin{align}
h \sim \frac{\uperp}{\Omega}
\end{align}
is less than $b$. This assumption is safe in the shear-dominated regime because $b/h \sim \vh^{3/2}/(\uperp u^{1/2}) \gtrsim (\vh/u)^{3/2} > 1$, where we have used the fact that $\uperp \lesssim u$ for statistical systems of gravitationally-excited bodies. This inequality is validated by our analysis below.  

We now assess the importance of weak but frequent encounters at impact parameters $b_{\rm dist} \gg b$. Such an encounter imparts a kick $\Delta u \sim u(b/b_{\rm dist})^2$. The kick is randomly oriented relative to the initial direction of $u$, so $N_{\rm weak} \sim (b_{\rm dist}/b)^4$ encounters are required to effect an order-unity change in $u$. But the encounter rate only increases by a factor of $(b_{\rm dist}/b)^2$ (one factor from geometry and another from the shear speed). Thus we are making an error of order $(b/b_{\rm dist})^2 \ll 1$ in our expression for $d\ln u/dt$. From similar arguments, we conclude that encounters with impact parameter $R_H < b_{\rm close} < b$ contribute a logarithmic correction to $d\ln u/dt$, while encounters within the Hill sphere, for which $\Delta u$ is capped at $\sim$$v_{\rm H}$ \citep{gls04} contribute less.

The impact parameter to appreciably change the vertical velocity $\uperp$ is 
\begin{align}
\bperp &\sim b \left(\frac{u}{\vh}\right)^{1/2}  \nonumber \\
&\sim R_{\rm H}.
\end{align}
The vertical velocity is harder to change because only a fraction $h/\bperp$ of the gravitational force acts in the $z-$direction. The associated evolution equation is
\begin{align}
\frac{d\ln \uperp}{dt} \sim \frac{d\ln u}{dt} \times \left(\frac{u}{\vh}\right).
\label{eqn:duperpdt_shear}
\end{align}

\subsubsection{Dispersion-dominated regime}
Eventually, eccentricities grow enough that $u > \vh$. In this ``dispersion-dominated'' regime, the impact parameter to change $u$ by an order-unity factor is
\begin{align}
b &\sim \frac{Gm}{u^2} \nonumber \\ 
&\sim \Rh\left(\frac{\vh}{u}\right)^2,
\end{align}
and the relative velocity for encounters is $u$.

The evolution of $u$ divides into two regimes:
\begin{align}
\frac{du}{dt} \sim \frac{\Np u^2}{a^2 h} \times b \times \begin{cases} h & \text{if } b > h \text{ (``2D'')} \\ b & \text{if } b < h \text{ (``3D'')} \end{cases}.
\label{eqn:dudt_dispersion}
\end{align}
The geometry is 2D if the particle disk height $h < b$, otherwise it is 3D.

For deflections to $\uperp$, we identify two impact parameters depending on the geometry. When the geometry is 2D, the impact parameter is defined by:
\begin{align}
&\Delta \uperp \sim \frac{Gm}{\bperptwod^2} \times \frac{h}{\bperptwod} \times \frac{2\bperptwod}{u}  \sim \uperp \nonumber \\ 
&\rightarrow \bperptwod \sim \left(\frac{\vh}{u}\right)^{1/2}\Rh.
\label{eqn:bperptwod}
\end{align}
Equation \ref{eqn:bperptwod} uses the impulse approximation for the vertical deflection, and assumes that $u > \uperp$ so that the former controls the timescale of the encounter. The geometric correction term in the acceleration, $h/\bperptwod$, caps out at unity, whence:
\begin{align}
\bperpthreed \sim \Rh \left(\frac{\vh}{u}\right)\left(\frac{\vh}{\uperp}\right).
\label{eqn:bperpthreed}
\end{align}
The evolution of $\uperp$ divides into two regimes:
\begin{align}
\frac{d\uperp}{dt} \sim \frac{\Np\, u\, \uperp}{a^2 h} \times \begin{cases} \bperptwod\, h & \text{if } \bperptwod > h \text{ (``2D'')} \\ \bperpthreed^2 & \text{if } \bperptwod < h \text{ (``3D'')} \end{cases}.
\label{eqn:duperpdt_dispersion}
\end{align}

\subsubsection{Comparison to simulations}
\begin{figure}
\centering
\includegraphics[width=\columnwidth]{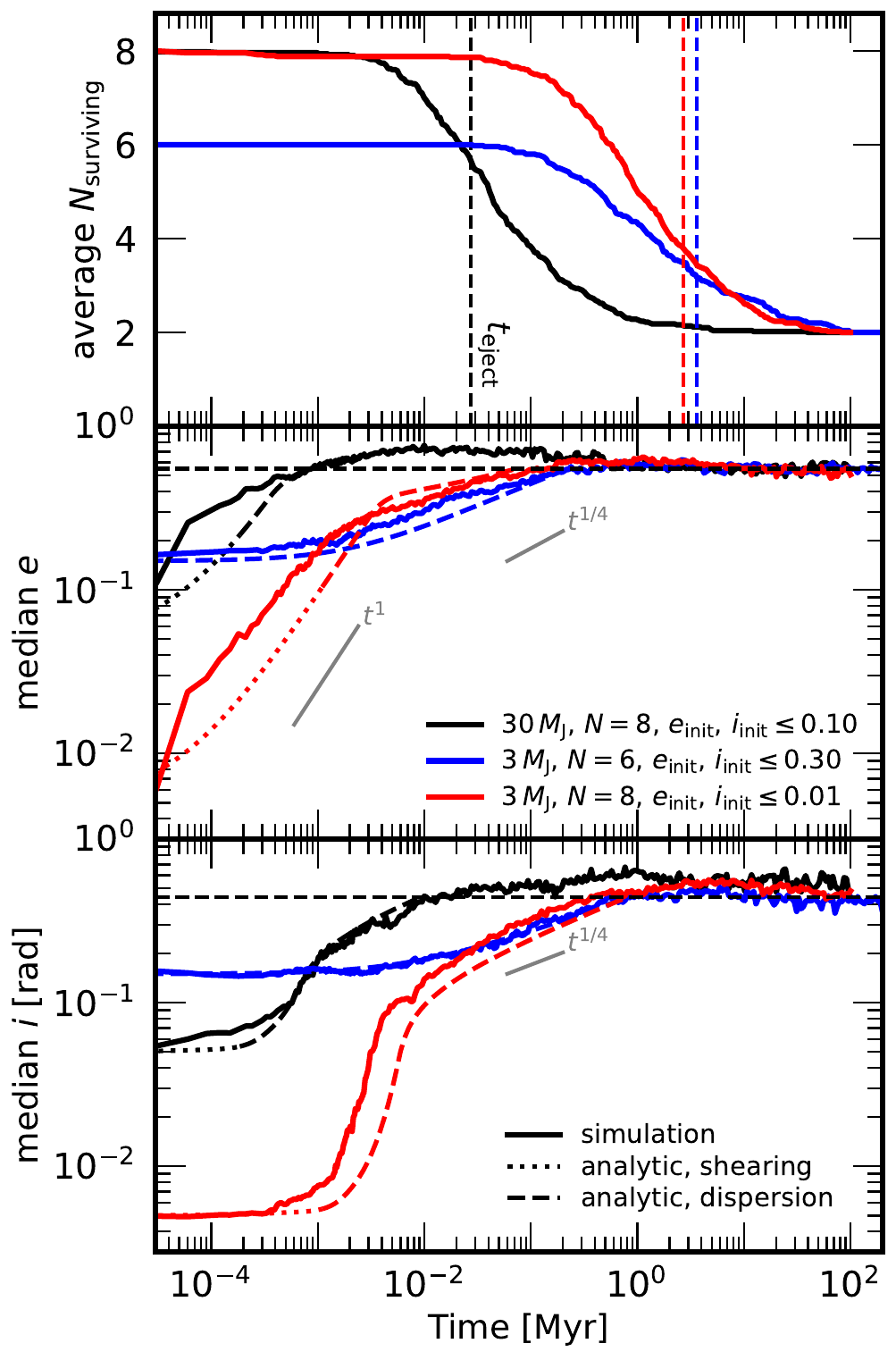}
\caption{Comparison between $N$-body integrations and viscous stirring theory. Solid curves show results from simulations with parameters as labeled. The vertical dashed lines in panel (a) mark our order-of-magnitude estimate for the timescale to eject bodies. Dotted and dashed curves in panels (b) and (c) show semi-analytic solutions from integrating the equations of viscous stirring. The dotted portion of these curves represent the shear-dominated regime when the random velocity $u$ is less than the Hill velocity $\vh$. The dashed portions represent the dispersion-dominated regime when that inequality flips. Power-law scalings that obtain in certain limits are indicated in gray. We cut off the analytic curves when $e$ and $i$ reach $\sim$0.5, at which point ejections kick in and our model no longer applies.}
\label{fig:analytic}
\end{figure}

We numerically integrate equations \ref{eqn:dudt_shear}--\ref{eqn:duperpdt_dispersion} to obtain $e(t) = u(t)/\vk$ and $i(t) = \uperp(t)/\vk$. Because our viscous stirring model is only accurate to order of magnitude, in these integrations we insert order-unity factors $F_e$ and $F_i$ into the stirring rates $du/dt$ and $d\uperp/dt$, respectively. To compare with our $N$-body runs, we set the characteristic semimajor axis $a = 30$ au because it is the midpoint in logspace of our simulated systems. We also use as initial conditions $u_{\rm init} = \mathrm{max}\,e_{\rm init}\vk/2$ and $u_{\perp, \rm init} = \mathrm{max}\,i_{\rm init}\vk/2$, where $\mathrm{max}\,e_{\rm init}$ and $\mathrm{max}\,i_{\rm init}$ are the upper bounds of the initial eccentricity/inclination distributions used in a given simulation. With normalization constants fixed to $F_e = 3$ and $F_i = 7.5$, Figures \ref{fig:analytic}b and \ref{fig:analytic}c show that the analytic solutions reproduce the $e(t)$ and $i(t)$ curves well.

From comparing the analytic and numerical results, we highlight a few pieces of intuition. Initially, in the shear-dominated regime (dotted portion of the curves), we see that eccentricities grow rapidly whereas inclinations hardly change. This behavior can be seen in our model. From equations \ref{eqn:bshear} and \ref{eqn:dudt_shear}, $u \propto t^1$. Particles exit the shear-dominated regime when $u \sim \vh$, which happens in a time $t_H \sim (\Np \Omega (\Rh/a)^2)^{-1}$. In the same time, inclinations only grow by $i/i_{\rm init} \sim 1 + t/t_H \sim \mathcal{O}(1)$, as can be seen from equation \ref{eqn:duperpdt_shear}. 

Upon entering the dispersion-dominated regime (dashed portion of curves), the situation flips. 
Now, inclinations grow super-exponentially (equation \ref{eqn:duperpdt_dispersion} in the 2D regime). But this situation does not continue forever. When inclinations grow enough
that the geometry switches to 3D, $d\ln \uperp /d \ln u \sim (u/\uperp)^2$. Thus the system tends toward equipartition with $\uperp \sim u$. At this stage, eccentricities and inclinations grow as $t^{1/4}$ (equation \ref{eqn:dudt_dispersion} with the condition $u \sim \uperp$).

We can also obtain an order-of-magnitude estimate for the ejection timescale. Ejections become common when the typical random velocity reaches $u \sim \vk/2$ ($e \sim 0.5$), such that just one more strong scattering suffices to unbind companions.
Plugging this condition into the 3D version of equation \ref{eqn:dudt_dispersion}, we obtain
\begin{align}
t_{\rm eject} &\sim \Np^{-1}\left(\frac{\Mstar}{m}\right)^2 P_{\rm orb} \nonumber \\ 
&\sim \Np^{-1}\left(\frac{a}{r}\right)^2 \Theta^{-2}  P_{\rm orb}, 
\label{eqn:teject}
\end{align}
where $P_{\rm orb}$ is the orbital period at the characteristic semimajor axis $a$ (see also \citealt{tremaine_1993} who obtains the same scaling from energy diffusion arguments).
The second line above can be compared to $t_{\rm col} \sim \Np^{-1}(a/r)^2P_{\rm orb}$, the timescale for a physical collision in the limit $\Theta \ll 1$ and negligible gravitational focusing.
Figure \ref{fig:analytic}a marks $t_{\rm eject}$ for various runs (vertical dashed lines) and shows that it roughly coincides with the point when $\sim$50\% of objects have been ejected. 

\subsection{Equilibrium distribution}
\label{subsec:phase_space}
The model above describes how random velocities grow. But it lacks two features. First, it does not describe how the random velocities saturate, as observed in our simulations. Second, it only addresses median values, and not the full distribution. In this subsection, we develop an analytic model for this final distribution. Underlying our model is the idea that the planets' eccentricities perform a random walk driven by a series of uncorrelated gravitational encounters. But a single planet will not execute a random walk forever. That is because a body that reaches $e=1$ is ejected from the system. Our approach draws from \cite{murray-clay_chiang_2006}, who consider the one-dimensional random walk of a particle enclosed by two absorbing boundaries. Our problem differs from theirs in two ways. First, because eccentricity is a vector, $\vec{e} = (e\cos\varpi,\,e\sin\varpi)$ for periapse longitude $\varpi$, we need to consider a two-dimensional random walk. Second, we need only consider one absorbing boundary, namely a circle of radius $e=1$ in the eccentricity plane. Given this setup, we calculate the steady-state shape of the eccentricity distribution. Similar statistical treatments have been used to study the dynamics of stellar triples \citep{stone_leigh_2019, kol_2021, ginat_perets_2021}.

We label as $f(e,t)$ the number of bodies per unit area in the eccentricity plane, so that there are $2\pi e f de$ bodies with eccentricities between $e$ and $e + de$. The azimuthally symmetric, two-dimensional diffusion equation reads
\begin{align}
\frac{\partial f}{\partial t} = \frac{D}{2}\left[\frac{\partial^2f}{\partial e^2} + \frac{1}{e}\frac{\partial f}{\partial e} \right].
\end{align}
The second term in brackets accounts for how the phase-space area grows as $e$. The diffusion coefficient $D$ encodes the physics of viscous stirring from previous subsections; we do not explicitly model that physics here, and instead just treat $D$ as a constant. We seek solutions whose shape does not change with time, which we write as $f(e,t) = g(e)\exp(-\lambda t)$. Plugging this form into the diffusion equation yields
\begin{align}
\frac{1}{e}\frac{d}{d e}\left(e\frac{d g}{d e}\right) = -k^2 g,
\end{align}
where $k^2 \equiv 2\lambda/D$. This is Bessel's equation of order zero. We impose two conditions on the solution. The first is that it should be finite for $0 \leq e \leq 1$. The second is that  $g(1) = 0$, appropriate for our absorbing boundary \citep{grimmett_stirzaker_2001a}. A solution that satisfies both conditions is $g(e) = J_0(2.4e)$, where $J_0$ is a zero-order Bessel function of the first kind.\footnote{Technically, the general solution is a sum over all modes $J_0(k_ne)$ for which $k_n$ is a root of $J_0$. The value $k = 2.4$ gives the first of these. We neglect other modes with larger $k_n$ because they decay much faster, following $\exp(-\lambda t) = \exp(-k_n^2 Dt/2)$. }
 Multiplying by 2$\pi e$ and normalizing, we obtain the probability density function
\begin{align}
\frac{dP}{de} = 2e \times 2.32\, J_0(2.4\, e).
\label{eqn:dpde}
\end{align}
Here we have written the right-hand side as the product of two terms to make explicit the connection between our distribution and the classic ``thermal'' distribution $dP/de = 2e$. The latter obtains when the density of states $f(e)$ is uniform, so that $dP/de$ merely increases with $e$ because of the extra phase-space area. The absorbing boundary condition at $e=1$ forces the extra Bessel function term.

Finally, we integrate equation \ref{eqn:dpde} to obtain the associated cumulative distribution function
\begin{align}
P(<e) = 1.93eJ_1(2.4e),
\end{align}
where $J_1$ is the order-one Bessel function of the first kind.\footnote{Here we used the rule $\int_0^{x} t^{\nu+1}J_{\nu}(t) dt = x^{\nu+1}J_{\nu+1}(x)$ \citep[][their equation 11.3.20]{abramowitz_stegun_1972}. }

Figure \ref{fig:ehist} shows this analytic distribution reproduces the simulation results well. In particular, it does a better job than the thermal distribution, which predicts far too many objects at high eccentricity. We conclude that the saturation at $\eeq \sim 0.5$ seen in our simulations represents a balance between ejection and viscous stirring as planets random walk through phase space.

\begin{figure}
\centering
\includegraphics[width=\columnwidth]{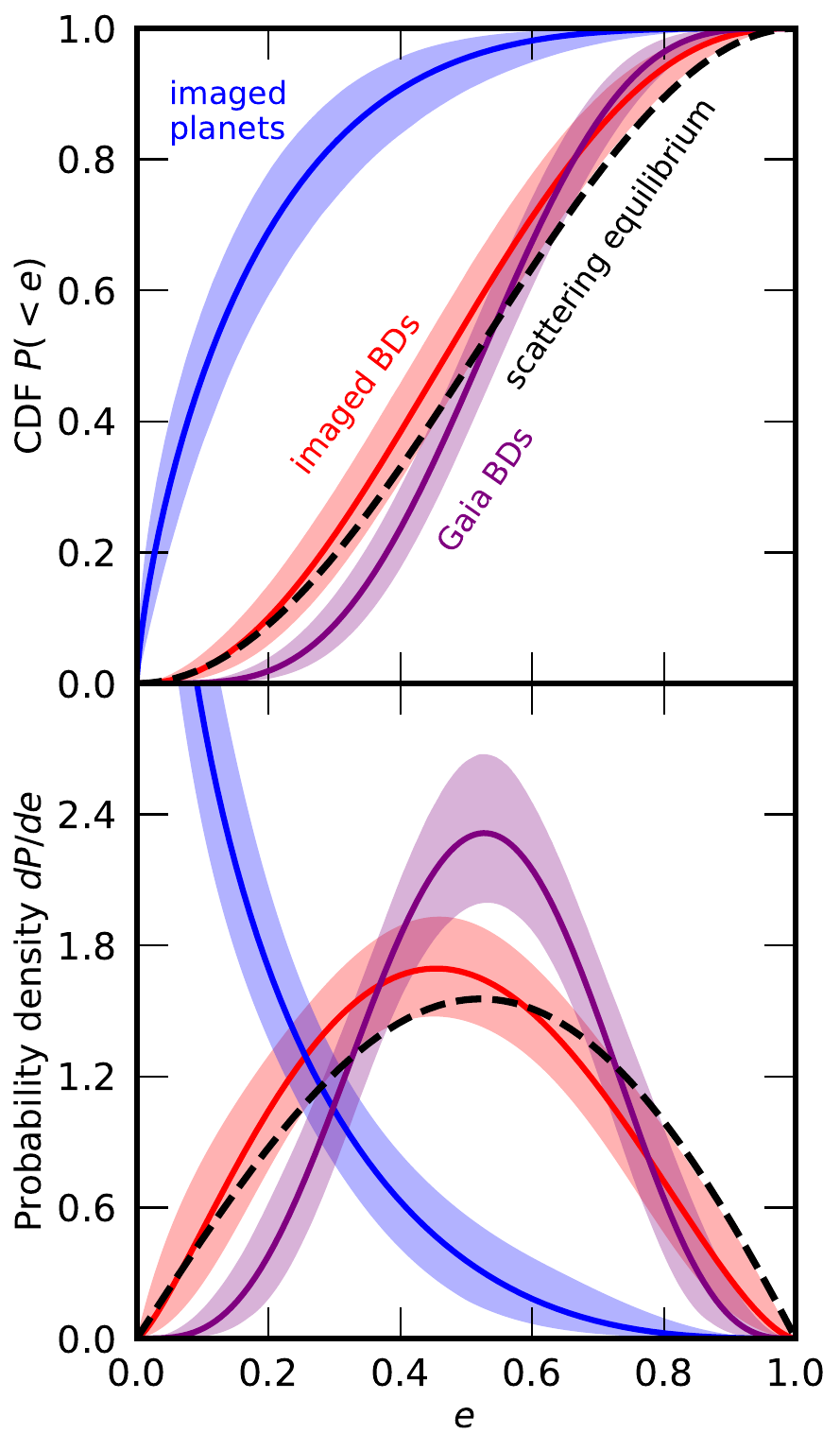}
\caption{Comparison between observations and scattering theory. The blue and red solid curves show the eccentricity distributions of giant planets ($\lesssim 10\,\Mj$) and brown dwarfs ($\gtrsim 10\,\Mj$) obtained from direct imaging at separations $\gtrsim 10$ au (\citealt{roberts_etal_2026}, their uniform prior model). The purple curve shows data for 10-20$\Mj$ brown dwarfs at separations of $\sim$1-4 au discovered by \textit{Gaia} (\citealt{bowler_etal_2026}, their fig.~6). Shaded bands represent 1$\sigma$ uncertainties.
The black dashed curves show our predicted equilibrium distribution for populations of scattering bodies. We suggest that the excited orbits of brown dwarfs were established in a period of dynamical instability and scattering. Eccentricities may be lower for directly imaged planets because instability is harder to trigger at lower masses (see Fig.~\ref{fig:en_cdf}).}
\label{fig:bd}
\end{figure}

\section{Summary and discussion}
\label{sec:summary}
We have studied how planet-planet scattering plays out far from the star. In this regime, physical collisions are rare and ejections are common (Safronov numbers $\gg$ 1). We showed that as long as systems start out sufficiently packed, the final eccentricity and inclination distributions are independent of practically all initial conditions. This equilibrium distribution is broad and peaks at $\eeq \sim \ieq \sim 0.5$. The final number of bound companions is usually one or two. Although scattering is chaotic, we showed that its outcomes can be
reproduced statistically with analytic models based on viscous stirring theory and phase-space arguments. 

Our results are applicable to giant planets and low-mass brown dwarfs beyond an au or so (for reference, a 1$\Mj$ companion at this distance has a Safronov number of $\sim$1, scaling as $m^1a^{1}$). Brown dwarfs detected at these distances commonly exhibit large orbital eccentricities \citep[e.g.][red and purple curves in Figure \ref{fig:bd}]{roberts_etal_2026, bowler_etal_2026}. We propose that they were excited by scattering. Figure \ref{fig:bd} shows that the observed eccentricity distributions of  brown dwarfs from \textit{Gaia} and direct imaging\footnote{The imaging data from \cite{roberts_etal_2026} include brown dwarfs exceeding $\sim$30$\Mj$ in mass. Our scattering model may be inappropriate for such massive objects because the system would behave more like a stellar multiple. But from inspecting their data by-eye, the eccentricity distribution does not seem very different if we exclude the most massive brown dwarfs. At these large companion masses, bordering on the binary star regime, eccentricities may be set at birth by the fragmentation of the parent molecular cloud.} compare well against the scattering equilibrium. That the median $e \sim 0.5$ for both the imaged and astrometric populations is also encouraging, since our predicted equilibrium eccentricity distribution does not depend on semimajor axis so long as $\Theta \gg 1$.

Compared to the brown dwarfs, planets ($\lesssim 10\,\Mj$) exhibit lower eccentricities (blue curve in Fig.~\ref{fig:bd}). We can think of two reasons why systems of giant planets might be less susceptible to scattering. First, it is harder to destabilize systems of lower-mass companions. As we showed in Figure \ref{fig:en_cdf}, systems of Jupiter-mass companions need initial multiplicities $\gtrsim 5$ to reach statistical equilibrium, compared to systems of $30\,\Mj$ companions that only need multiplicities of $\sim$3. Another contributing factor might be that giant planets are commonly protected from close encounters by resonance locks. Indeed, about 1/3 of imaged planets are near 2:1 resonance (the four planets in HR 8799, plus the two in PDS 70; see also \citealt{wright_etal_2011} who estimate a similar fraction for giants discovered in radial velocity surveys). 
Still, the large eccentricities of some distant giants like 51 Eri b, HIP 65426 b, and HD 135344 Ab (all $e \sim 0.5$; \citealt{blunt_etal_2023, stolker_etal_2025, balmer_etal_2026}) suggest that a fraction of them might have suffered through a dynamical instability. It may be that the eccentricity distribution is dominated by low-$e$ systems that remained stable, plus a sprinkling of high-$e$ systems that did not (see fig.~9 of \citealt{roberts_etal_2026} for some hints of this).

We emphasize that although we have interpreted the observed eccentricity distributions as a consequence of dynamics, 
formation physics may still have a role to play. Massive companions weighing $\sim$10-30 $\Mj$ are the most likely to have formed via the fragmentation of a gravitationally unstable disk (see \citealt{bryan_etal_2021} and \citealt{xuan_etal_2024} for evidence supporting this interpretation). Such environments may naturally birth crowded systems ripe for instability. Simulations of such disks commonly find that where one fragment collapses, a few others collapse nearby \citep{hall_etal_2017, jennings_chiang_2021, schib_etal_2025}. Second, small initial eccentricities/inclinations of order $h/a$, seeded by gravito-turbulence, may help trigger dynamical instability. And finally, gravito-turbulent density fluctuations may interfere with the protective influence of resonances \citep{adams_etal_2008}.

A few different observations would help paint a more complete picture of outer-system dynamical histories. First, we would be especially interested in mapping out the incidence of resonance for distant giants as a function of time. Perhaps the breaking of resonance locks causes some giant planet systems to go unstable \citep{nagpal_etal_2024}, as is thought to be the case for small, close-in planets \citep{dai_etal_2024, li_etal_2025, choksi_etal_2026}. \textit{Gaia} should help with this by detecting giant planets around stars of a variety of ages.
Another avenue is to constrain the distribution of orbital inclinations. Scattering is usually assumed to establish inclinations comparable to eccentricities. We showed that this is only true for the most crowded initial conditions. But more generally, inclinations are slower to excite, and require more crowded initial conditions to reach statistical equilibrium (Fig.~\ref{fig:incev}). This behavior may explain why many cold Jupiters exhibit large eccentricities but low mutual inclinations (\citealt{handley_etal_2026}; \citealt{lammers_etal_2026}; but see \citealt{biddle_zhang_2026} who find more evidence for equipartition). For imaged companions, radial velocity measurements of the companions (not the star) with next-generation spectrographs like HISPEC will help break inclination-eccentricity degeneracies \citep{xuan_etal_2021, venkatesan_etal_2025}. Finally, scattering far from the star ejects most companions. Thus counts of free-floating planets and brown dwarfs from \textit{Roman} can help constrain how many bodies each system started with (see \citealt{hadden_wu_2026} for a study of how much scattering contributes to the free-floating population).

There are also a couple of avenues for future theoretical work. First, our study assumed that companions in a given system were all of equal mass. It would be useful to understand how $\eeq$ and $\ieq$ depend on the spread in mass. Second, it could be interesting to adapt our analytic scattering theory to inner planetary systems with $\Theta \ll 1$. Our viscous stirring framework should hold up to $e \sim v_{\rm esc}/\vk \sim \Theta^{1/2}$, at which point bodies begin to physically collide. Perhaps our random walk approach could  be adapted to use a boundary condition that accounts for mergers instead of ejections.

\newpage 
\section*{Acknowledgments}
We are grateful to Eve Lee for conversations that catalyzed 
this work. We also thank Brendan Bowler, Dan Fabrycky, and Jerry Xuan for thoughtful comments on a draft of this paper, and Sarah Blunt, Yoram Lithwick, and Jason Wang for helpful discussions. NC thanks the Heising-Simons foundation for their support through the 51 Pegasi b fellowship.


\bibliography{planets_nick}

\appendix 

\section{Other parameters}
\label{sec:appendix_params}
\begin{figure}
\centering
\includegraphics[width=0.55\textwidth]{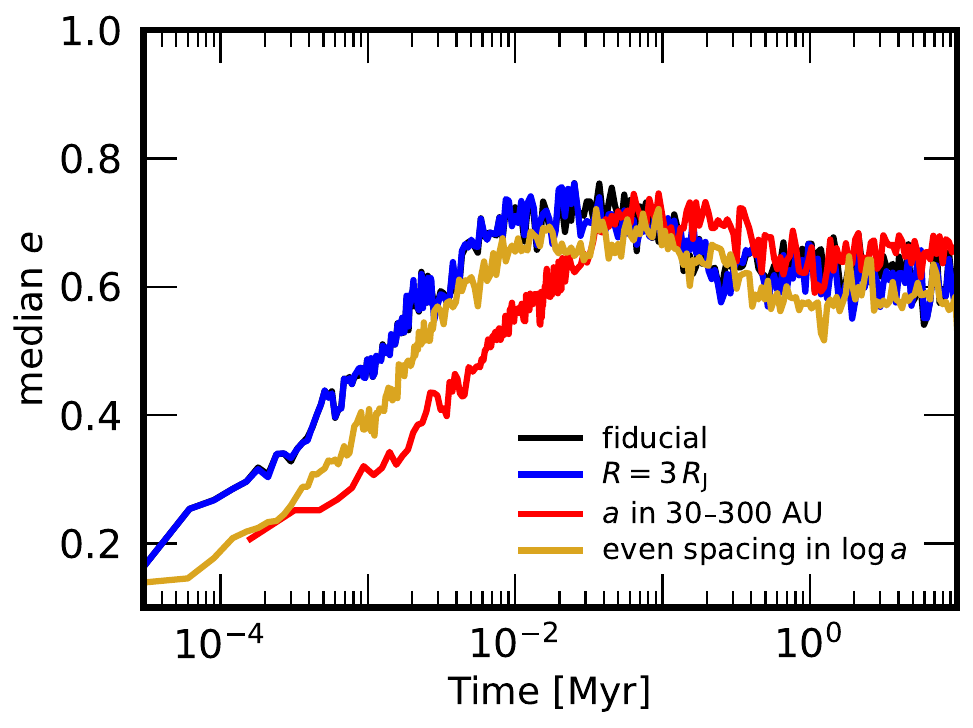}
\caption{Results of $N$-body integrations varying some parameters not considered in the main text. The black curve shows results for a model with $\Np = 6$ objects of mass $\Mp = 30\,\Mj$ and radii $\Rp = 1\,\Rj$, laid down randomly from a uniform distribution in logspace between 10 au and 100 au. The blue curve plots results from a run in which we inflate the planet radii to 3$\Rj$; the red curve shifts the initial semimajor axis range outward by a factor of 3; and the gold curve shows a run in which the planets are initialized with constant spacings in $\log a$ between 10 au and 100 au.
}
\label{fig:nuisance}
\end{figure}

In Section \ref{sec:nbody}, we showed that the outcome of our simulations was independent of the planet masses, their initial eccentricities and inclinations, and their initial multiplicity. Figure \ref{fig:nuisance} tests three other parameters. First, we try inflating the radii of bodies from our default 1$\Rj$ to 3$\Rj$. The figure shows this produces indistinguishable evolutions, as expected because our modeled systems sit firmly in the $\Theta \gg 1$ regime in which their physical sizes are irrelevant.  Second, we try shifting the initial semi-major axis range outward, from 10-100 au to 30-300 au. Doing so merely lengthens the time it takes to reach equilibrium by a factor $\sim 3^{3/2} \approx 5$. Finally, we test a model in which we initialize planets so that they have constant spacings between 10 au and 100 au, instead of laying them down randomly over the same range. In this case, we see some delay in the initial linear growth of eccentricities, probably because the randomized spacings are more prone to dynamical instability.

\end{document}